\documentclass{optica-article}

\journal{opticajournal}
\articletype{Research Article}
\usepackage{amsmath,graphicx}
\usepackage{placeins}

\begin{document}

\title{Photon Number Resolved Hong–Ou–Mandel Interference of Two Independent Weak Coherent Sources using Pixelated Superconducting Single Photon Detector}
\author{Gokul Agasthilingam\authormark{1}, Varun Raghunathan\authormark{1,*}}
\address{\authormark{1}Department of Electrical Communication Engineering,
Indian Institute of Science, Bengaluru 560012, India}
\email{\authormark{*}varunr@iisc.ac.in}

\begin{abstract*}
We experimentally investigate photon-number-resolution (PNR) applied to the post-selection of the Hong-Ou-Mandel (HOM) interference output between two independent weak coherent pulses (WCPs). The detection events at the two output ports of the HOM setup are recorded by setting two distinct threshold classes to resolve single- and multi-photon events from the read-out of a multi-pixel superconducting nanowire single-photon detector (SNSPD). The measured HOM interference dip shows a clear increase in temporal width and visibility for the case of PNR-selected single-photon coincidence detection when compared to photon number agnostic threshold coincidence detection. Both temporal width and visibility are found to increase with the WCP mean photon number. The estimated upper-bound for the single-photon coincidence yield obtained by incorporating decoy-states for the inputs also shows a significant improvement in the estimated visibility from 77.7\% for simple threshold to 90.9\% for PNR selected detections. These observations are attributed to the improved capability to resolve single-photon coincidence events at the expense of multi-photon ones, especially for small time delays between the input WCPs. The experimental findings are validated using detailed theoretical models. The impact of the improvement in HOM interference performance with PNR selection on measurement device-independent quantum key distribution (MDI-QKD) is also studied. An overall increase in secret key rate and transmission distance are observed along with an improved tolerance to timing misalignment between incoming WCPs are observed using a three-decoy state MDI-QKD model.
\end{abstract*}

\section{Introduction}

Hong-Ou-Mandel (HOM) interference is an important two-photon interferometry technique used to test for photon indistinguishability~\cite{Hong1987}. It underpins the measurement of Bell states using simple linear optical components ~\cite{Calsamiglia2001}. It also forms the essential building-block for more advanced quantum functionalities such as entanglement swapping ~\cite{Pan1998}, quantum teleportation~\cite{Bouwmeester1997},and for realizing quantum
repeaters ~\cite{Briegel1998}.  The contrast and temporal widths extracted from the
HOM interference experiments are sensitive measures
of the temporal, spectral, polarization, and
spatial-mode overlap of the interfering
states~\cite{Wang2019HOM,Drago2024HOM}. This makes HOM interferometry a useful tool for optical source characterization, basic quantum measurements, metrology, and error monitoring in quantum key distribution ~\cite{Ferreira2015,Lo2012,Yuan2014}. In particular, measurement device-independent quantum key distribution (MDI-QKD) relies on an HOM interference measurement between two independent quantum states at the central node for performing two-dimensional Bell state measurements. In practical implementation of time-bin encoded MDI-QKD, weak coherent pulses (WCP) prepared in two non-orthogonal bases are sent to the central node for detecting specific coincidence patterns for useful key exchange ~\cite{Lo2012,Curty2014FiniteMDI}. HOM interference at the central measurement node is utilized in these experiments to estimate the phase error and thereby bound the achievable secret key rate~\cite{Kim2013,Chen2016}. The use of nearly indistinguishable weak coherent states is known to limit the visibility of the HOM interference dip to a maximum of $50\%$ ~\cite{Chen2016,Moschandreou2018} due to the superposition of various photon number states present in the coherent state input. 

 
Single photon detectors used in QKD implementations are commonly operated in a threshold-based detection mode agnostic to the number of photons being detected (termed here as \textit{simple threshold}) detection mode, which limits their capability to select single photon detection events~\cite{Moschandreou2018}. Superconducting nanowire single-photon detectors (SNSPDs) have the ability to resolve photon number through their pixelated architecture generating electrical pulses of varying amplitude levels depending on the number of photons incident~\cite{Schapeler2024}. By setting multiple threshold levels for counting the electrical output, single- and multi-photon detection events can be discriminated (termed here as \textit{photon number resolution} - PNR detection mode). Electrical discrimination of multi-photon states with the ability to resolve as many as four photons has been previously demonstrated using a single-pixel SNSPD~\cite{Cahall2017}. A 28-pixel parallel SNSPD with a single-line readout has also been used to demonstrate increased photon-number detection efficiency ~\cite{Stasi2025}. Multi-pixel SNSPD with parallel read-out has also been used to achieve secret key rate as high as $64$~Mbps over $10$~km distance in a time-bin encoded QKD implementation~\cite{Grunenfelder2023}. Detection statistics obtained from multi-pixel detectors have been proposed as countermeasures against detector blinding attacks in QKD~\cite{Gras2021}. PNR detectors have also been used to directly observe photon-bunching at the output of a beam-combiner with nearly indistinguishable single-photon input states \cite{DiGiuseppe2003,Zhu2020}.

In the context of using WCPs for QKD, decoy states of varying brightness levels are used to overcome potential photon number splitting (PNS) attacks, by  estimating the single photon yield ~\cite{Lo2012}.  Decoy-state methods are used to  estimate single photon pair coincidences, specifically in HOM interferometer ~\cite{Aragoneses2018} and in MDI-QKD ~\cite{Chan2014MDIModel}. The ability to perform PNR detection can potentially augment the single photon estimation capability when combined with decoy states. HOM interference using weak coherent states combined with PNR detection capability has been proposed as a scheme to bound the photon coincidence probability ~\cite{Zhang2020}. To the best of our knowledge, there are no experimental studies on PNR detection applied to HOM interferometry by leveraging the recent advances in pixelated SNSPDs to clearly quantify the benefits it can offer and the implications it can have in practical QKD implementations. 

In this work, we compare simple threshold and PNR-selected coincidence measurements obtained from the HOM interference of two independent WCPs.  Here, PNR-selected events specifically refers to the selection of single-photon detection. This is enabled by setting two different threshold levels for the SNSPD electrical read-out to separate 1 and 2+ photon detection events, denoted here as LOW and HIGH response classes, respectively. From the measured PNR-selected HOM interference dip, we observe a clear increase in the temporal width and visibility in comparison to the simple threshold detection scheme. We also observe a clear improvement in the lower-bounded single-photon coincidence profile with the estimated visibility increasing from 77.7\% for simple threshold detection to 90.9\% for PNR selection. These experimental observations are validated using detailed theoretical models as well. Furthermore, we theoretically examine the impact of 
PNR selection on a three-intensity MDI-QKD model by comparing the estimated secret key rates and its tolerance to relative timing mismatch. The improved HOM interference metrics is found to result in higher secret key rates with improved tolerance to timing mismatch between the input WCPs. This results in an overall improvement in secret key exchanged across an extended QKD run in the presence of random temporal mismatch.

\section{PNR Characterization of SNSPD}

\begin{figure}[!htbp]
\centering
\includegraphics[width=0.9\linewidth,height=0.62\textheight,keepaspectratio]{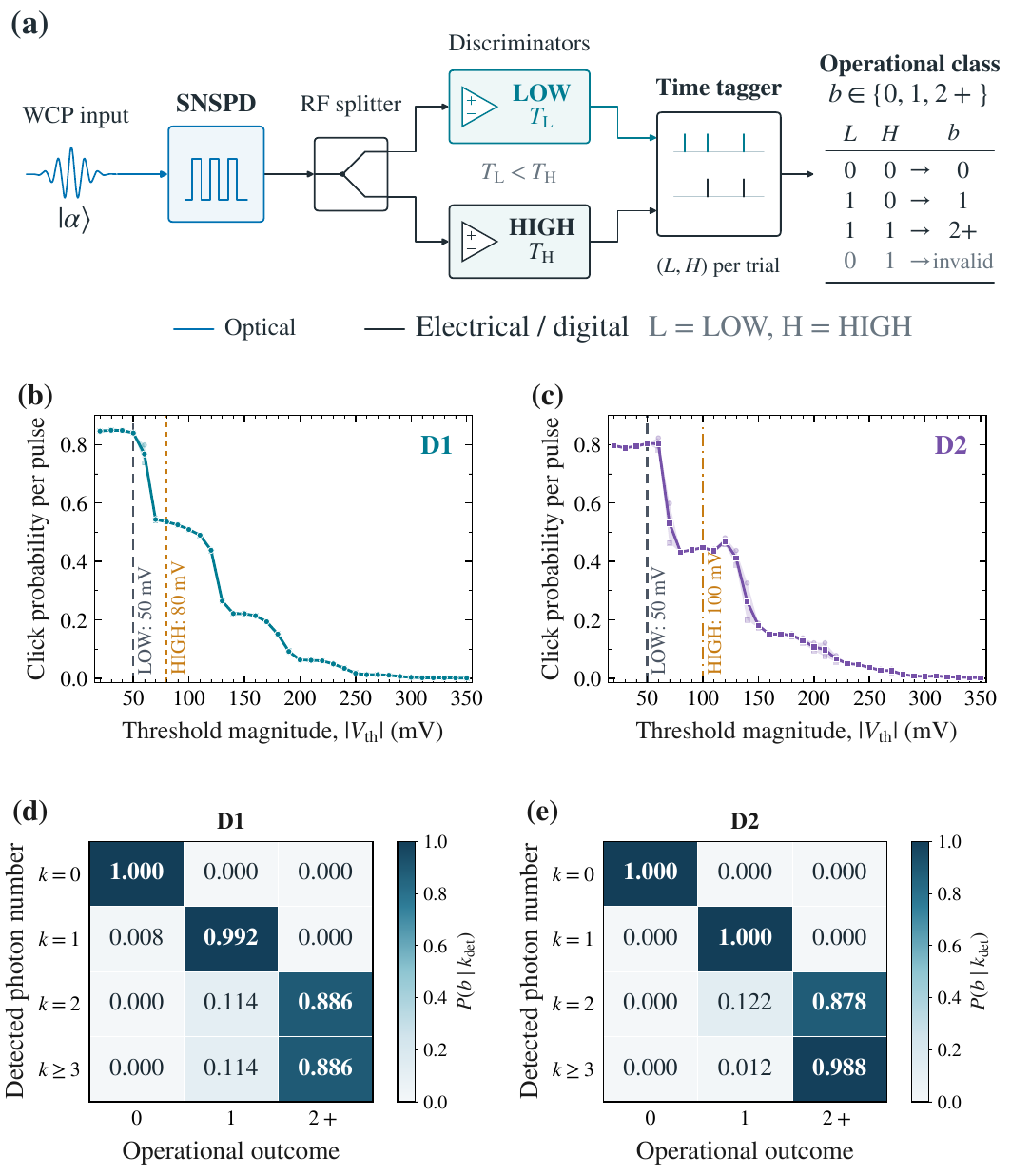}
\caption{Characterizing PNR capability of SNSPD. (a) Schematic of the experimental set-up used for PNR detection. The table shows the paired outputs and the corresponding operational outcomes. Measured click probability per pulse versus threshold magnitude for: (b) D1, and (c) D2. Vertical lines denote the selected LOW (HIGH) thresholds voltage settings. Reconstructed response matrices \(R_{bk}^{(d)}=P(b_d=b\mid K_{\mathrm{det}}=k)\) for: (d) D1, and (e) D2.}
\label{fig:readout}
\end{figure}

We first characterize the PNR response of the SNSPD using the experimental set-up as shown in Fig.~\ref{fig:readout}(a).  A fiber-coupled distributed feed-back laser (Eblana Photonics) operating at a center wavelength of $1550~\mathrm{nm}$ and a nominal spectral linewidth of $100~\mathrm{kHz}$ is used as the input light source. The laser output is modulated using an intensity modulator (iXBlue MXER-LN-10) driven with the electrical waveform generated from an arbitrary waveform generator (Tektronix AWG5204), and subsequently attenuated using electronic variable optical attenuators (Thorlabs VOA50-APC) to generate the WCPs. The resulting optical pulses have a temporal duration of $400~\mathrm{ps}$ at a repetition rate of $10~\mathrm{MHz}$. The generated WCPs are incident on a fiber-coupled 4-channel SNSPD ((ID Quantique, ID281). Each channel of the SNSPD is composed of 8 sub-pixels enabling PNR detection. The electrical output of the individual SNSPD channels are split using an 3dB RF power splitter and fed to two separate inputs of a time-correlated single-photon counting module (ID Quantique ID900), set to the LOW and HIGH voltage threshold levels. The corresponding binary detection outcomes are denoted as $L_d$ and $H_d$, respectively, for each SNSPD channel, $d$. The combinations $(L_d,H_d)=(0,0)$, $(1,0)$ and $(1,1)$ define the operational outcomes of PNR detection corresponding to $b_d=0$, $1$ and $2+$ photons detected, respectively. These outcomes are summarized in the table shown in Fig.~\ref{fig:readout}(a). The time tagger clicks for the two of the SNSPD channels are recorded for a time duration of 10 seconds with increasing threshold voltage settings. The total number of time tagger clicks at each threshold voltage is normalized with respect to the total input WCP transmitted to calculate the click probability per pulse. Fig.~\ref{fig:readout}(b) and (c) shows the click probability per pulse as a function of the threshold voltage for two SNSPD channels, denoted as D1 and D2, respectively. The step profile in these plots denote the PNR capability of the SNSPD. For each detector, the LOW threshold is chosen just before the first step in click probability curve and HIGH threshold within the plateau immediately following this step. Based on Fig.~\ref{fig:readout}(b) and (c), the threshold levels of  $50 (80)~\mathrm{mV}$ and $50 (100)~\mathrm{mV}$ for D1 and
D2, respectively are identified corresponding to LOW (HIGH) response classes. 

To characterize the assignment of detected photons to
the operational PNR outcomes, a calibration is performed, where the mean photon number of the input WCP is swept and resolved into different outcome classes. The probability of the detection occurring in an outcome class for an incident mean photon number of $\mu_d$ is given as:

\begin{equation}
p_d(b\mid\mu_d)=\sum_{k=0}^{\infty}P(b_d=b\mid K_{\mathrm{det}}=k)p_k(\mu_d)\qquad 
\label{eq:response}
\end{equation}
where, $p_k(\mu_d)=e^{-\mu_d}\frac{\mu_d^k}{k!}$ is the poisson distribution for the incoming photons. The reconstructed response matrix consisting of elements $R^{(d)}_{bk} = P(b_d=b\mid K_{\mathrm{det}}=k)$ gives information about each outcome class $b_d = b$ when the detected photon was $K_{\mathrm{det}}=k$ in the SNSPDs~\cite{Lundeen2009}. This response matrix is obtained from equation (\ref{eq:response}) using a constrained maximum-likelihood reconstruction, which is described
in the supplementary material, section S1. In the numerical reconstruction, photon numbers
$k\geq3$ are grouped into a single multi-photon detection class. The reconstructed response matrices for detectors D1 and D2 are shown in Fig.~\ref{fig:readout}(d) and (e), respectively. These matrices characterize the photon-number discrimination achieved by thresholding the electrical readout from the SNSPD. Strong positive correlation is observed between the detected photon number and the corresponding operational outcomes as seen from the high probability values denoted by the dark blue entries in the response matrices.

\section{HOM Interference Experiments} 
\begin{figure}[!htbp]
\centering
\includegraphics[width=1.0\linewidth,height=0.62\textheight,keepaspectratio]{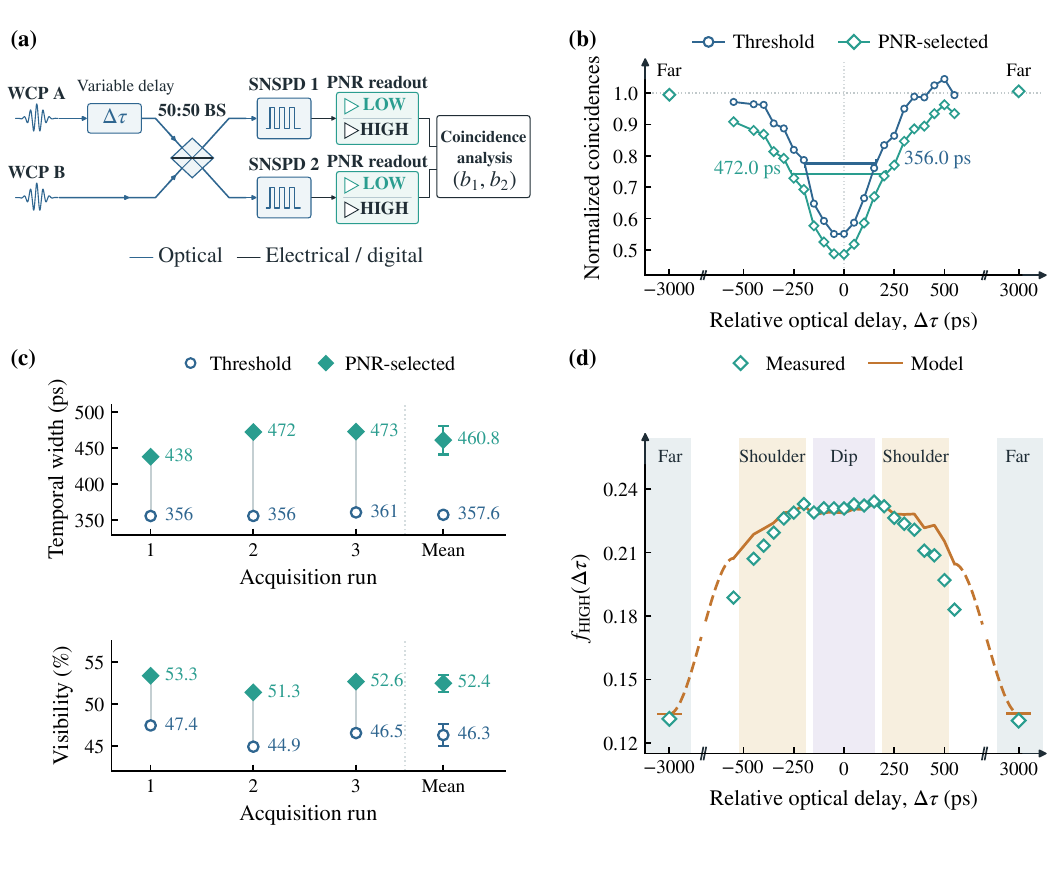}
\caption{Hong--Ou--Mandel (HOM) interference experiments with
WCP inputs for both simple threshold and PNR selective coincidence detection.
(a) Schematic of the experimental set-up used for HOM interference experiments.
(b) HOM interference plot showing the normalized coincidence events as a function of varying time delay between the input WCPs for simple threshold (blue circles), and PNR-selected (green diamonds) coincidence detection.
(c) Full widths at half depth (upper) and visibilities (lower)
extracted for three acquisition runs of the HOM interference experiments. The mean and standard deviations are also shown.
(d) Fractional HIGH response coincidence
extracted from the HOM interference measurements across the three acquisition runs.
Green diamonds shows the measured values, and the red
curve shows the theoretical model.
The shaded regions refer to the dip, shoulder, and far-delay regions of the HOM interference plots.}
\label{fig:hom}
\end{figure}

For the HOM interference measurements, two independent WCP sources, denoted as WCP A and B, are generated using the laser source, intensity modulator, and variable optical attenuator as described in Section 2. A schematic of the HOM interference set-up is shown in Figure~\ref{fig:hom}(a).  Each WCP propagates through $50$~km of optical fiber before reaching the interferometer to mimic the propagation through a QKD channel. The two WCP inputs interfere on a balanced $2\times2$ fiber-based beam combiner (Thorlabs, PN1550R5A2). A motorized variable optical delay line (Agiltron, MDTD-01C111323) is used to change the relative optical delay among the two WCPs before interfering at the beam combiner. Simple threshold and PNR-selected coincidences are obtained from the same recorded LOW and HIGH responses, allowing both detection schemes to be compared under identical experimental settings. Each WCP train contains randomly interleaved signal, decoy and vacuum intensity settings, with mean photon numbers denoted by $u$, $v$ and $w$, respectively. These mean photon numbers are set at the input to each $50$~km fiber, before transmission. All nine intensity pairs are identified from the recorded input sequence. The HOM interference plot is acquired by recording the coincidence detection events for 24 different time delay settings.

For each intensity pair $AB$ and relative optical delay $\Delta\tau$, simple threshold coincidence require a LOW response from both detectors, irrespective of the recorded HIGH response. PNR-selected coincidences additionally require the absence of a HIGH response from either of the detectors. The corresponding coincidence probabilities for simple threshold and PNR-selected coincidence detections are given as:
\begin{equation}
Q_{\mathrm{th}}(\Delta\tau)
=
\frac{N_{L_1=L_2=1}(\Delta\tau)}
{N_{AB}(\Delta\tau)}
\label{eq:Qth}
\end{equation}

\begin{equation}
Q_{\mathrm{pnr}}(\Delta\tau)
=
\frac{N_{L_1=L_2=1,\;H_1=H_2=0}(\Delta\tau)}
{N_{AB}(\Delta\tau)}
\label{eq:Qpnr}
\end{equation}
here, \(A,B\in\{u,v,w\}\) denotes the intensity settings of the WCP pair. The numerators represent the coincidence counts satisfying the respective detection rules for the chosen intensity pair. The denominator, $N_{AB}(\Delta\tau)$ is the total number of input pulse pairs prepared with settings $(A,B)$, including those producing no detections. 

Figure~\ref{fig:hom}(b) shows the  coincidence plot as a function of varying time delay between the two WCP inputs considering only the $uu$ events, for the case of simple threshold (blue curve) and PNR-selected (green curve) detections. The coincidence plots are normalized to their corresponding value at far time delay, $\Delta\tau=\pm3000~\mathrm{ps}$. The signal mean photon number for these measurements was set at $u=0.56$.  The temporal width measured as the full width at half depth position from the HOM coincidence plot are marked in the figure. 
The corresponding visibility metric is calculated as: ${V}_j=1-Q_{j,\min}/Q_{j,\mathrm{far}}$, with  $j\in\{\mathrm{th},\mathrm{pnr}\}$. $Q_{j,\min}$ denotes the minimum coincidence probability at zero time delay,
and $Q_{j,\mathrm{far}}$ denotes the corresponding far time delay coincidence probability. Three acquisition runs of the HOM interference plots are recorded for each time delay setting, and the corresponding temporal widths and
visibilities are obtained, as shown in Fig.~\ref{fig:hom}(c). Across the three acquisition runs, the mean $\pm$ standard deviation of the temporal widths are: $(357.6\pm2.8)~\mathrm{ps}$ for simple threshold detection and $(460.8\pm19.8)~\mathrm{ps}$ for PNR-selected coincidence detection. The corresponding visibilities are: $(46.3\pm1.3)\%$ and $(52.4\pm1.0)\%$, respectively. Visibility values slightly above 50\% has been reported previously obtained in previous reports of WCP-based HOM interference experiments~\cite{Sun2016,Jin2013}. Nonetheless, a clear increase in both the temporal width and visibility are consistently observed for PNR selection when compared to simple threshold based detection.  The increase in temporal width of the HOM interference plot points to an apparent increase in coherence without changing the laser source and an increased tolerance to temporal mismatch between the input WCPs. In combination with the improvement in interference visibility, these are attributed to the post-selection of single-photon coincidence events. 

To understand the selective rejection of HIGH response coincidence events on the relative time delay between the two WCPs, Figure~\ref{fig:hom}(d) plots the fractional HIGH response coincidence probability as a function of time delay for the HOM interference experiment (green data points). The fractional HIGH response coincidence events  is obtained by normalizing the HIGH response coincidence probability with the simple threshold coincidence probability as follows: $f_{\mathrm{HIGH}}(\Delta\tau)=1-Q_{\mathrm{pnr}}(\Delta\tau)/Q_{\mathrm{th}}(\Delta\tau)$. The maximum value of $f_{\mathrm{HIGH}}(\Delta\tau)$ is obtained at zero time delay, which gradually decreases along the shoulders of the HOM interference plot, reaching a minimum value for far time delay values. This plot provides clear evidence of the selective rejection of HIGH response events close to the zero time delay when compared to far time delay with PNR-selected coincidence detection. This results in an increased visibility, reaching above 50\% and a broadening in the temporal width of the HOM interference plot with PNR-selected detections. Figure~\ref{fig:hom}(d) also shows the fractional HIGH response coincidence probability obtained from a theoretical model (red curve). The theoretical model considers the WCP interference at the beam combiner and the electrical response of the pixelated SNSPD. This accounts for the variation in photon-arrival times and overlapping electrical pulses to determine whether the HIGH response threshold is exceeded, contributing to the coincidence events rejected for each time delay settings. More details about the theoretical model used to calculate the coincidence probability is given in  the supplementary material, section~S4.

\begin{figure}[!htbp]
\centering
\includegraphics[width=\linewidth,height=0.62\textheight,keepaspectratio]{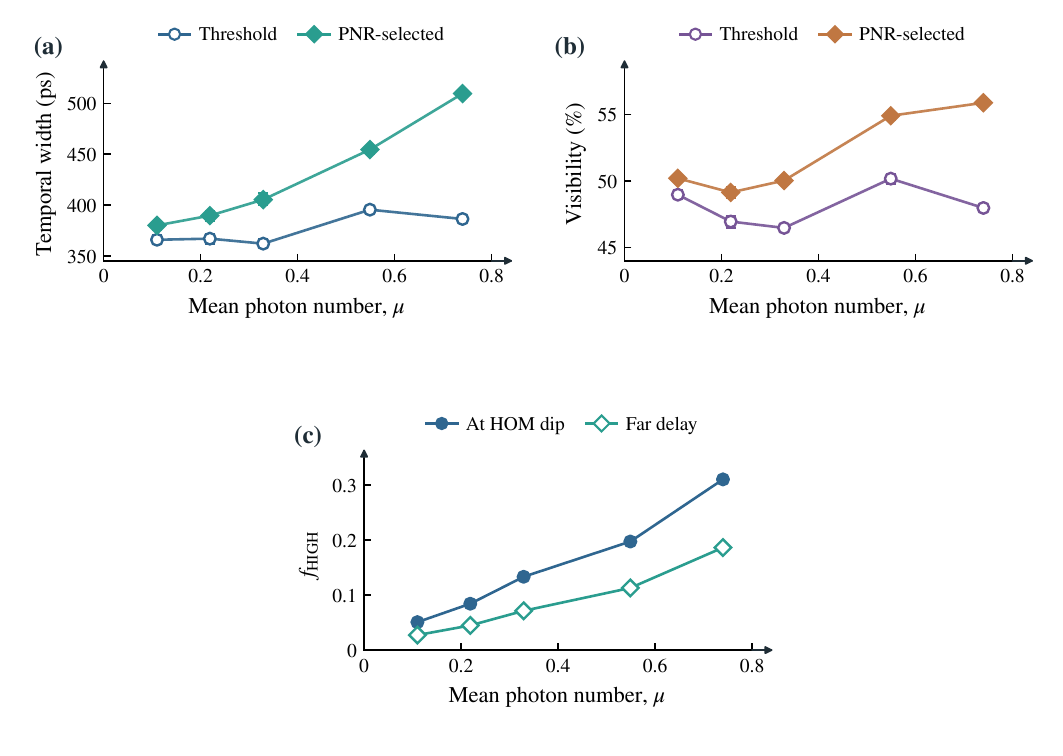}
\caption{Input mean photon number dependence of HOM interference metrics. (a) Full width at half depth, and (b) visibility obtained from the measured HOM interference plots shown as a function of increasing mean photon number $\mu$. Open circles denote simple threshold detection, and filled diamonds denote PNR-selected coincidence detection.(c) Fractional HIGH response coincidence events, $f_{\mathrm{HIGH}}$, as a function of increasing mean photon number $\mu$ for zero time delay (filled blue circles) and far time delay (open green diamonds). Far delay refers to measurements at $\Delta\tau=\pm3000$~ps.}
\label{fig:brightness}
\end{figure}

The HOM interference experiment was repeated for five different input mean photon numbers set identically for the two input ports of the HOM interferometer. The mean photon numbers chosen here are typical values for signal states in MDI-QKD experiments \cite{Rubenok2013RealWorld}. Figure~\ref{fig:brightness}(a) and (b) show the extracted temporal width and visibility, respectively, for both simple threshold and PNR-selected detections as a function of varying mean photon number. With increasing mean photon number, a clear increase in the temporal width and visibility are observed for the PNR selective detection, consistent with the observations in Figure~\ref{fig:hom}(d). For the simple threshold detection scheme, minimal variation to the temporal width and visibility are observed for the range of mean photon numbers considered. The percentage increase in temporal width and visibility are calculated as $3.9\%$ and $2.5\%$, respectively for the lowest mean photon number setting ($\mu=0.110$), which increases significantly to $32\%$ and $16.5\%$ for the highest mean photon number setting ($\mu=0.74$). The increase in mean photon number results in a corresponding increase in multi-photon detection at the output of HOM interferometer. This leads to an increase in HIGH response events, which get effectively rejected when performing single-photon PNR selection. This results  in an increase in  temporal width and HOM visibility as a function of mean photon number. This is seen in Figure~\ref{fig:brightness}(c), in which the fractional HIGH response coincidence events is shown as a function of varying mean photon number. A clear increase in the fraction of HIGH response events observed with increasing mean photon number, with a larger value at zero time delay when compared to far time delay. 

\FloatBarrier
Next, we examine whether the PNR-selected detection improves the post-selected single-photon pair interference visibility. For this, we make use decoy-states at the input to bound the single-photon coincidence contributions \cite{Aragoneses2018}. For source settings $A,B\in\{u,v,w\}$ and detection mode $x\in\{\mathrm{th},\mathrm{pnr}\}$, the measured gain
$Q_{AB}^{(x)}(\Delta\tau)$ is obtained by dividing the number of coincidences in the corresponding detection class by the number
of input pulse pairs prepared with settings $(A,B)$. For
phase-randomized WCP inputs, this gain can be expressed as\cite{Navarrete2018}:
\begin{equation}
Q_{AB}^{(x)}(\Delta\tau)
=
\sum_{n,m=0}^{\infty}
p_n(\mu_A)\,p_m(\mu_B)\,
Y_{nm}^{(x)}(\Delta\tau),
\label{eq:decoy-mixture}
\end{equation}

where, $p_n(\mu)=e^{-\mu}\mu^n/n!$, and
$Y_{nm}^{(x)}(\Delta\tau)$ is the coincidence yield for specific photon number outcomes of $n$ and $m$ at the two inputs. 
The three intensity settings at each input results in nine different decoy intensity pairs used for evaluating the gain as a function of varying time delay. For the
decoy-state encoding, the coincidence yields for fixed photon numbers of $n$ and $m$ are considered to be independent of the intensity settings, resulting in the nine different gain equations jointly constraining the same set of yields. At each time delay, the nine different experimentally measured gain values, along with the effective photon-number statistics, are used to constrain the yields in equation
~\eqref{eq:decoy-mixture}. The lower and upper bounds of the single-photon coincidence yields denoted as: $Y_{11}^{(x),L}$ and $Y_{11}^{(x),U}$ are obtained by minimizing and maximizing $Y_{11}^{(x)}$, respectively, over the yields consistent with the constraints, subject to $0\leq Y_{nm}^{(x)}\leq1$. These bounds specify the range of single-photon pair yields consistent with the measured gains.
The upper-bound on the single-photon coincidence yields at zero time delay and the lower-bound on the  single-photon coincidence yield for far time delay give a conservative lower-bound on the single-photon pair interference visibility as follows:
\begin{equation}
\begin{aligned}
{V}_{11}^{(x)}
&=1-\frac{Y_{11,\mathrm{dip}}^{(x)}}
              {Y_{11,\mathrm{far}}^{(x)}}
&\geq
1-\frac{Y_{11,\mathrm{dip}}^{(x),U}}
        {Y_{11,\mathrm{far}}^{(x),L}}
\equiv {V}_{11}^{(x),L}
\end{aligned}
\label{eq:single-pair-visibility-bound}
\end{equation}
provided $Y_{11,\mathrm{far}}^{(x),L}>0$. Here, the zero and far time delay yields are considered for the same detection class ($x$), with the  procedure applied separately for simple threshold and PNR-selected coincidence events to compare the bounded visibility. The measured gain values, effective photon-number statistics, and the details of the numerical bounds are provided in the supplementary material, section S3.

Figure~\ref{fig:model}(a) shows the estimated upper bound for the single-photon coincidence yield \(Y_{11}^{U}\) obtained from the experimental measurements for the simple threshold and PNR-selected detections as a function of varying time delay between the input WCPs (data points). We have also developed a theoretical model to estimate the single-photon coincidence yields by considering the electrical response of the multi-pixel SNSPD with arrival time mismatch between the input WCPs, the threshold detection into LOW and HIGH response events, and the calculation of the coincidence probabilities separately for PNR-selected and simple threshold detection. The theoretical model developed is discussed in detail in the supplementary material, section S4. We use the coincidence probabilities for the nine decoy-state pairs in the decoy-state gain expression given in equation \eqref{eq:decoy-mixture} to estimate the upper bound for the single-photon coincidence yield, following the same procedure as for the experimental data. The  solid curves in Figure~\ref{fig:model}(a) represent the results of the theoretical model showing good agreement with the experimentally extracted data. Combining the upper bound at the dip with the corresponding far-delay lower bound gives a
conservative estimate of the lower-bound of the single-photon coincidence visibility, as given in equation~\eqref{eq:single-pair-visibility-bound}. A comparison of the yields and visibilities obtained from the experiments and theoretical model is summarized in the table shown in  Figure~\ref{fig:model}(b). The experimentally obtained visibility values are  \(77.7\%\) for simple-threshold detection, which increases to \(90.9\%\) for PNR-selected detection, the corresponding numbers obtained from the theoretical model are \(76.4\%\) and \(88.7\%\), respectively. These results clearly point to PNR selection providing a tighter lower bound on the single-photon coincidence yield and hence on the visibility metric when combined with decoy-state transmission. More detailed HOM coincidence plots, repeatability measurements, and HIGH response control experiment results are summarized in the supplementary material, section~S2.

\begin{figure}[!htbp]
\centering
\includegraphics[width=\linewidth,height=0.8\textheight,keepaspectratio]{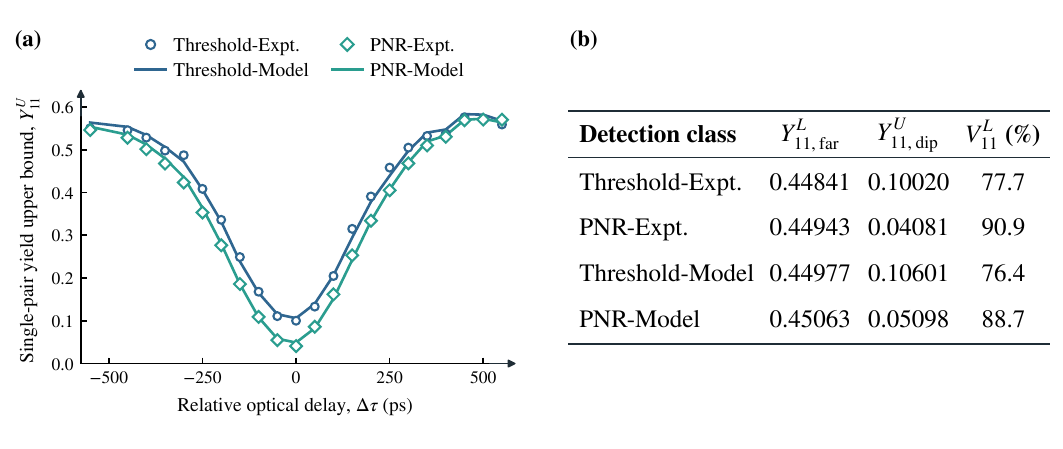}
\caption{(a) Decoy-state single-photon-pair yield upper bounds
$Y_{11}^{U}$ as a function of relative optical delay for threshold
and PNR-selected coincidences. Open markers show bounds obtained
from measured gains; solid lines show the corresponding model results.
(b) Far-delay yield lower bounds, dip yield upper bounds, and the
resulting visibility lower bounds, calculated using
$V_{11}^{L}=1-Y_{11,\mathrm{dip}}^{U}/Y_{11,\mathrm{far}}^{L}$.
The labels 'Expt.' and 'Model' denote the experimentally extracted and theoretically modeled
results, respectively.}
\label{fig:model}
\end{figure}

\section{Application of PNR Detection to MDI-QKD: Theoretical Modeling}

Next, we investigate the benefits offered by PNR resolved single-photon coincidence measurements for MDI-QKD in terms of the estimated secret key rate and its tolerance to timing mismatch between the incoming WCPs. We develop a three-intensity MDI-QKD model to compare the secret key rates for the case of simple threshold and PNR-selected detections taking into account the source settings and transmission condition. For time-bin encoded MDI-QKD, a successful Bell-state measurement is identified by the detection of singlet state \(\left|\psi^{-}\right\rangle\), which corresponds to a LOW response at D1 in the early time bin and a LOW response at D2 in the late time bin, or vice versa~\cite{Chan2014MDIModel}. In our receiver model, the first LOW response for each detector identifies the corresponding detection. Simple threshold detection retains these patterns irrespective of the HIGH responses, while the PNR-selected single-photon detection additionally requires that neither of the detectors produces HIGH response across the time-bins considered. 
For each intensity pair and basis chosen, the probabilities of the retained patterns is used to calculate the gain, while the accepted events with incorrect bit correlations is used to estimate the error \cite{Chan2014MDIModel}. These quantities are used in the decoy-state analysis for useful secret key-length estimation. Following the finite-key analysis framework, the estimated secret key length is expressed as ~\cite{Curty2014FiniteMDI}:

\begin{equation}
\ell_{\mathrm{est}}
=
\left[
s_{Z,11}^{L}
\left(1-h_2(\bar{\phi}_{X}^{U})\right)
-\lambda_{\mathrm{EC}}
-\Delta_{\mathrm{sec}}
\right]_{+},
\label{eq:mdi-key-length}
\end{equation}
here, $s_{Z,11}^{L}$ denotes the lower bound on the number of single-photon-pairs obtained from the singlet-state detections which contributing to the $Z$-basis key, $\phi_X^{U}$ is the upper bound on the phase-error with $\bar{\phi}_X^{U}=\min(\phi_X^{U},1/2)$, $h_2$ denotes the binary entropy function, $\lambda_{\mathrm{EC}}$ denotes the estimated  error-correction leakage, $\Delta_{\mathrm{sec}}$ denotes the additional verification and privacy-amplification terms. The subscript '+' on the right hand side refers to: $[z]_{+}=\max(0,z)$ ensures the calculated secret key length does not become negative. The detector-response model and coincidence-selection rules used for the MDI-QKD modeling are same as the theoretical model for HOM single-photon coincidence estimation discussed in the supplementary material, section~S4. Decoy-state analysis gives the single-photon-pair $X$-basis bit-error upper bound, $e_{11}^{X,U}$. The phase-error upper bound, $\phi_X^{U}$, is then obtained by including a finite-sampling correction  \cite{Chan2014MDIModel,Curty2014FiniteMDI}. The estimated secret key rate per transmitted pulse pair (denoted in  units of bits/pulse pair) is: $R_{\mathrm{est}}=\ell_{\mathrm{est}}/N$, where $N$ is the total number of transmitted pulse pairs. Both detection modes use decoy-states with total mean photon number setting across both time bins of a qubit of $(u,v,w)=(0.55,0.05,0)$, chosen with probabilities $(p_u,p_v,p_w)=(0.50,0.35,0.15)$, respectively. The basis selection probabilities are: $p_Z=0.60$ and $p_X=0.40$, with equally probable bits. We assume a fiber attenuation of $0.2$~dB/km, detector efficiency of $0.80$, and dark-count probability of $10^{-7}$ per detector per time-bin. More details about the MDI-QKD model and the parameters used for finite-key estimation are summarized in the supplement material, section~S5.

Figure~\ref{fig:mdi-application}(a) compares the estimated secret key rates for simple threshold (dashed curve) and PNR-selected (solid curve) coincidence detection as a function of timing mismatch between the two WCP inputs arriving at the central node.  We consider 25~km transmission links on either side of the central node and a maximum number of transmitted pulse pairs of $N=10^{12}$. For zero optical time delay, the estimated secret key rate increases by $10.81\%$ (from $3.14\times10^{-5}$ bpp for simple threshold detection to $3.48\times10^{-5}$ bpp for PNR-selected detection). Furthermore, PNR-selected coincidence detection achieves positive secret key rate across a wider range of optical time delays (approximately $216.2~ps$ for simple threshold and $232.5~ps$ for PNR selection). Figure~\ref{fig:mdi-application}(b)  shows the estimated secret key rate as a function of transmission distance for four different time delay values considering both simple threshold (dashed curve) and PNR-selected detection (solid curve).  The PNR-selected detection achieves positive secret key rate for longer transmission distance when compared to the simple threshold scheme. This increase in transmission length is found to be especially significant for larger time delays, albeit with a decrease in the useful transmission length. For example, an optical time delay of 120~ps between the input WCPs results in approximately 29.7\% increase in total (Alice-to-Bob)transmission length from 35.69 to 46.31~km.

The ability to achieve positive secret key rate across a wider range of time delays results in increased tolerance to timing mismatch during the course of the MDI-QKD run without the need for elaborate timing synchronization between QKD runs.    To understand this, we model the effect of random time delays between the incoming WCPs on the MDI-QKD performance. The relative delay is modeled as a correlated random sequence bounded to within $\pm150$~ps, taking a new value for every $10^8$ transmitted pulse pairs and a correlation scale of $1.2\times10^{10}$ pulse pairs. This model represents gradual time drift, with a random addition of approximately $9.6$~ps standard deviation per update, as detailed in the supplementary material, section S5. Twenty independent runs are modeled for a maximum transmitted pair number of $N=10^{12}$ with the results analyzed considering both simple threshold and PNR-selected detection. The estimated secret key length as a function of number of transmitted pulse-pairs is shown in Figure~~\ref{fig:mdi-application}(c).   The total length of useful secret key increases from 17.53~Mbits for simple threshold detection to 23~Mbits with PNR-selection, representing a 31.2\% increase in accumulated secret key in the presence of timing mismatch between the incoming WCPs at the relay. The above observations can be attributed to the better rejection of multi-photon coincidence events across a wider range of time delays when using PNR-selected coincidences, thereby resulting in an improved single-photon yield estimate and a smaller number of key bits being discarded in error correction and privacy amplification steps. This has a cumulative effect on increasing the overall secret key length with an increase in the transmitted pulse pairs.

\begin{figure}[!htbp]
\centering
\includegraphics[width=0.95\linewidth,height=\textheight,keepaspectratio]{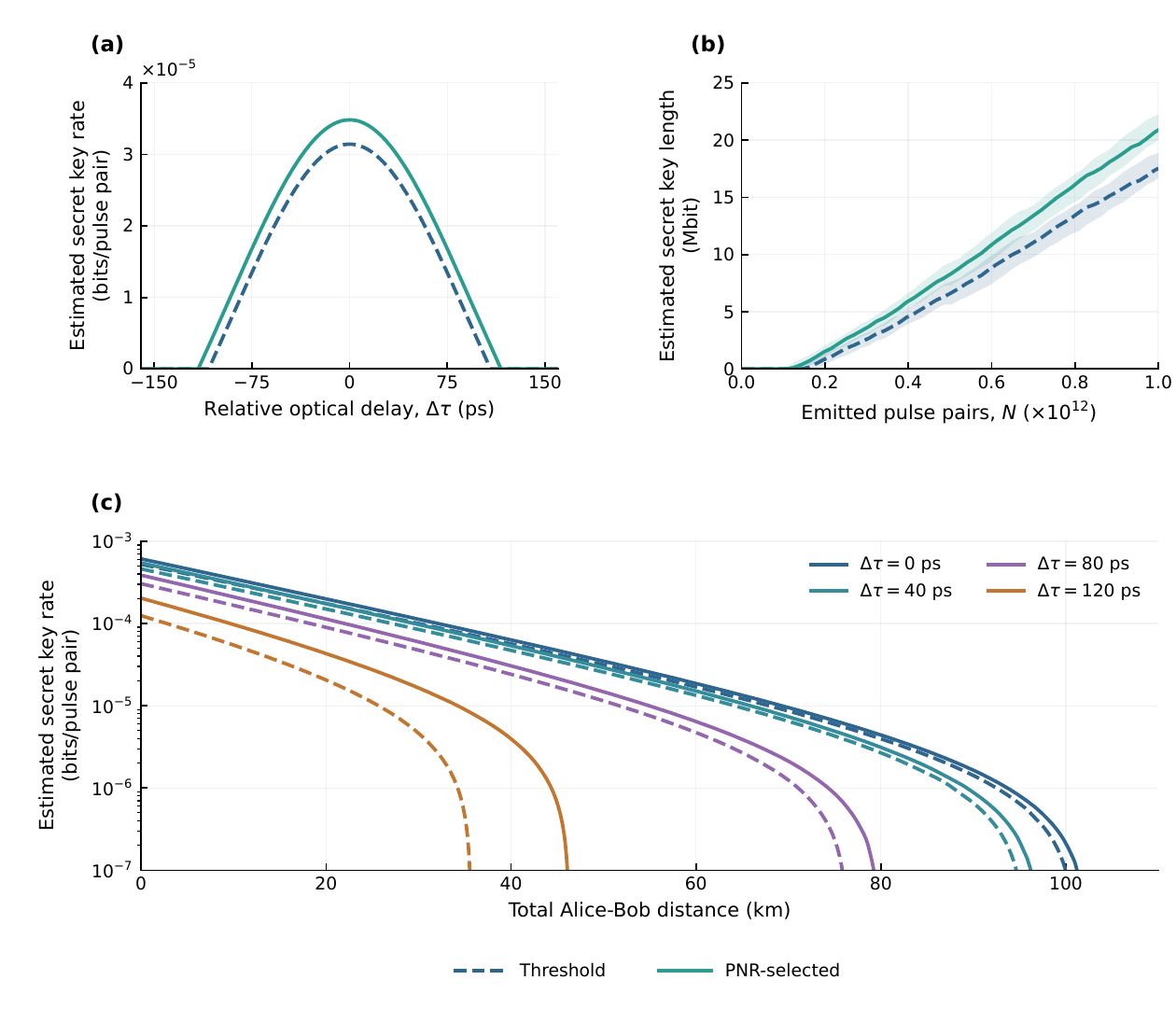}
\caption{Simulated MDI-QKD performance with simple threshold
(dashed curves) and PNR-selected (solid curves) coincidence detection. 
(a) Estimated secret key rate per pulse pair as a function of varying optical time delay.
(b) Estimated secret key rate per pulse pair as a function of total transmission distance from Alice-to-Bob for four different time delays: $0$, $40$, $80$, and $120$~ps.
(c) Estimated secret key length as a function of transmitted pulse pair number, $N$ considering random variation in time delay.}
\label{fig:mdi-application}
\end{figure}

\FloatBarrier

\section{Conclusion}
In this work we have demonstrated the benefits and potential application of utilizing PNR-based single-photon coincidence post-selection in a HOM interference experiment between two independent sources of WCPs. Separating the electrical read-out of a pixelated SNSPD into LOW and HIGH responses by setting different threshold levels provides a practical way to perform PNR and distinguish between PNR-resolved single-photon coincidences and photon number agnostic simple threshold coincidences. We first characterize the PNR capability of the SNSPD using WCP input of varying mean photon number to determine appropriate threshold levels. We subsequently perform HOM interference experiments using two independent WCPs, with the HOM dip showing a clear improvement in visibility (from 46.3 \% to 52.4 \%) and a broadening of its temporal profile (from 357.6 ps to  460.8 ps) for a fixed mean photon number of 0.56 per pulse.  Progressive improvement in visibility and temporal width are observed as a function of increasing mean photon number. By transmitting  decoy-states at the input, we also obtain upper bounds for single-photon coincidences, which also show a HOM-like dip as a function of time delay with significant improvement in the lower-bounded visibility from 77.7\% for simple threshold detection to 90.9\% with PNR-selection. These observations reveal the benefits of rejecting multi-photon coincidence events in improving the HOM interference profile. The temporal broadening of the HOM dip can be seen as an apparent increase in the coherence of the WCP inputs by selecting single-photon coincidence events without changing the spectral linewidth of the laser used for generating the WCPs.

The above findings are particularly relevant for MDI-QKD implementations that rely on interference between two independent transmitted states for determining phase error rates and in estimating secret key rates. The theoretical model for MDI-QKD considering PNR selection of single-photon coincidence events shows higher secret key-rates with improved tolerance to timing mismatch between the incoming WCPs. This results in an overall increase in the transmission distance across which positive secret-key rate is achieved, especially for higher time delays. In the presence of random time delay variations, an overall increase in useful secret-key exchange as a function of  number of pulse pairs transmitted during the course of the MDI-QKD experiment is observed.   The MDI-QKD analysis suggests that the PNR selection capability can complement active timing synchronization by improving its tolerance to temporal mismatch. The findings from this work point to the usefulness of combining PNR detection architectures with suitable post-processing for enhancing the useful secret-key extraction for future QKD implementations.

\begin{backmatter}
\bmsection{Funding}
Defense Research and Development Organization (DRDO), Government of
India, under the Defense Industry-Academia Center of Excellence-funded
project
(No.~DFTM/03/2020.88/P/40/JATC-P2QP-16/604/D(R\&D)/2020.88);
Department of Science and Technology, Government of India, under the
National Quantum Mission, Quantum Communication Technology-Hub.
\bmsection{Disclosures}
The authors declare no conflicts of interest.

\bmsection{Data availability}
Data underlying the results presented in this paper are not publicly
available at this time but may be obtained from the authors upon
reasonable request.

\bmsection{Supplemental document}
See Supplement~1 for supporting content.
\end{backmatter}

\end{document}